\documentclass[
 aip, jcp, longer
 amsmath,amssymb, longbibliography,
preprint, %
 reprint,%
]{revtex4-1}

\usepackage{graphicx}
\usepackage{dcolumn}
\usepackage{bm}
\usepackage{float}
\usepackage[utf8]{inputenc}
\usepackage[T1]{fontenc}\usepackage{amsmath}

\usepackage{comment}
\usepackage{amssymb}
\usepackage{xcolor}
\usepackage{float} 
\usepackage{dsfont}

\begin{document}

\title{Anti-synchronization in self-assembling Brownian oscillators}

\author{Tim E. Veenstra}
\affiliation{Soft Condensed Matter \& Biophysics, Debye Institute for Nanomaterials Science, Utrecht University, Princetonplein 1, 3584 CC Utrecht, The Netherlands}
\author{Ren\'e van Roij}
\affiliation{Institute for Theoretical Physics, Utrecht University,  Princetonplein 5, 3584 CC Utrecht, The Netherlands}
\author{Marjolein Dijkstra}
\affiliation{Soft Condensed Matter \& Biophysics, Debye Institute for Nanomaterials Science, Utrecht University, Princetonplein 1, 3584 CC Utrecht, The Netherlands}

\date{\today}
\begin{abstract} 

From the rhythmic firing of neurons to the coordinated motion of colloidal particles, synchronization shapes the behavior of complex systems. Here, we introduce a model where particles undergo Brownian motion, interact with each other, and oscillate with their own phases. 
We perform computer simulations to characterize the collective behavior of  Brownian oscillator systems in which particle interactions and  oscillator phases  are coupled. We find a rich state diagram comprising distinct oscillator states and thermodynamic phases, including synchronized gases and hexagonal crystals, anti-ferromagnetic anti-synchronized square crystals, locally  anti-synchronized clusters, disordered fluids without  synchronization or anti-synchronization, and locally synchronized clusters. 
We also find disordered, gel-like states with global anti-synchronization. Strikingly, these states become unstable when particle positions are frozen but persist when particles remain mobile and can reorganize their interaction network. This finding suggests that persistent network reorganization helps sustain collective anti-phase order. Developed for colloidal oscillators, our model may also provide insight into synchronization in cellular systems and adaptive  oscillator networks, including those in the brain. More generally, our results suggest that dynamic network reorganization may be  key to stabilizing anti-phase synchronization. 
 
\end{abstract}
\maketitle

\section{Introduction}

Oscillations are widespread in nature \cite{Winfree2001}, and interacting oscillators often synchronize  \cite{Strogatz2009}. Circadian rhythms, for instance, regulate physiological processes on  an approximately 24-hour timescale \cite{Herzog2007} as they are entrained to the Earth's day-night cycle by  external cues, particularly daylight \cite{Czeisler1986, Strogatz1987}. Other
examples include cardiac cells coordinating their activity to produce rhythmic contractions \cite{Michaels1987, Nitsan2016, Jia2023}; fireflies synchronizing their flashes \cite{Buck1976, Ermentrout1991}; crickets synchronizing their chirps \cite{Walker1969, Otte1992}; yeast cells coordinating metabolic oscillations \cite{DeMonte2007}; and motile cells coordinating their swimming \cite{Polin2009, Stocker2009, Taylor1951, Woolley2009, Zhang2025}. Cycles, rhythms, oscillations and their synchronization are therefore a key organizational principle in biological systems \cite{Winfree1967}.

More generally, synchronization also occurs in a large diversity of other systems: audiences may clap in unison, pedestrians can synchronize their steps while crossing a bridge, and metronomes can entrain to a common rhythm. 
Oscillations and synchronization also occur in chemistry and soft-matter systems.  Chemical oscillations are well-established, the classic example being the Belousov–Zhabotinsky reaction, which displays periodic color changes \cite{Winfree1984}. Colloidal droplets and hydrogel beads containing Belousov-Zhabotinsky reactants exhibit rich synchronization patterns that depend on their spatial arrangement in one and two dimensions \cite{Toiya2008, Toiya2010, Blanc2024}. Limit cycles have also been demonstrated in colloidal self-assembly    \cite{Veenstra2026}. In parallel, studies of physically rotating or pulsating active matter have renewed interest in colloidal-scale oscillators \cite{Liebchen2016, Levis2017, Levis2019, Tan2022, Zhang2023, Manacorda2025}. Recent work also shows that hydrodynamic interactions between active particles can synchronize their motion and oscillatory dynamics \cite{Heuthe2025, Leyva2026}.

Efforts to model biological rhythms and cycles have led to the development of mathematical oscillator models, among which the Kuramoto model is one of the best known \cite{Winfree1967, Kuramoto1975, Kuramoto1984, Strogatz2000, Acebrn2005}. In the classical Kuramoto model, each oscillator is represented by a single scalar variable that  specifies its phase along a cycle, and oscillators are coupled through the sine of their phase differences. Kuramoto showed that a sufficiently strong coupling can produce collective synchronization even when the oscillators have different natural frequencies \cite{Kuramoto1984}.

Many biological systems, however, exhibit more complex limit-cycle dynamics and waveforms \cite{Brown2004}; neurons, for example, undergo cycles of spiking and refractory periods \cite{Breakspear2010}. For weakly coupled oscillators with stable limit cycles, phase reduction can map their dynamics onto phase-only equations with a coupling function that is not necessarily sinusoidal. However, 
when the first harmonic dominates, these phase-only equations can be approximated by the Kuramoto model \cite{Breakspear2010}.

The Kuramoto model is commonly used to study in-phase synchronization \cite{Strogatz2000}, in which all oscillators share the same phase. Anti-phase synchronization, however,  has also had a long history, with one of its earliest documented examples coming from seventeenth-century observations of coupled pendulum clocks \cite{PenaRamirez2016}. Here, anti-phase synchronization refers to a state in which the oscillators divide into two populations: oscillators within each population are synchronized, while the two populations differ in phase by half a cycle. Anti-phase oscillatory patterns have also been reported in neuronal systems \cite{Ohta2005, Balzsi2001, Li2011, Myung2015}, as well as in genetic transcription \cite{Ueda2002, DelaIglesia2000}, bacterial biofilm metabolism \cite{Liu2017}, ecological food networks \cite{Vandermeer2004}, and laser states \cite{Wiesenfeld1990}.
 
For a single pair of identical coupled oscillators, it is immediately clear that phase-repulsive coupling can stabilize anti-phase synchronization. By contrast, stable anti-phase synchronization has been shown to be impossible in Kuramoto systems with more than two oscillators that are all-to-all  connected   \cite{Tsimring2005}. Oscillator networks with other topologies may support anti-phase synchronization in larger systems, although reported system sizes appear to be limited to approximately $N=20$ across the topologies studied \cite{VathakkattilJoseph2020}. Including higher-order harmonics in the coupling function may allow anti-phase synchronization in larger systems \cite{Wang2025}.

A limitation of standard Kuramoto network models is the implicit assumption of fixed connectivity: pairs of oscillators are coupled (or decoupled) for ever. Yet,  oscillators in many living and soft-matter systems are mobile, causing their interactions, and thus the network of connections, to change over time. The coupling between oscillator dynamics and physical motion has been studied within  so-called ``swarmalator'' models, which describe the collective behavior of self-propelling oscillators \cite{OKeeffe2017, GourabKumarSar2026}. These models  have been applied to biological systems in which active motility plays an important role \cite{Ceron2023}. 

In this work, we consider particles that both oscillate and undergo Brownian motion, in contrast to the self-propelled particles typically studied in conventional swarmalator models. These Brownian fluctuations can influence both the dynamics and thermodynamics of systems at the colloidal and cellular scale. Additionally, we introduce short-range Lennard–Jones-type interactions whose attractive component depends on the phase difference between the corresponding oscillators. This interaction provides a more physically motivated description of particle forces than the distance-independent attraction and long-range repulsion commonly used in swarmalator models. Alternatively, the stochastic Brownian motion of the oscillators that we consider may also be mapped upon systems of spatially static oscillators, such as neuronal networks, in which connections form and break stochastically depending on  the relative phase differences between the constituent nodes. In this sense, the energetic interactions between Brownian oscillators may be described through a Hebbian-like principle: “oscillators that fire together, wire together.”  Furthermore, because the thermodynamic phase behavior of Lennard–Jones systems is well characterized, our model provides a framework for examining the interplay between oscillator states and thermodynamic phase behavior. More specifically, we address the question whether the motion of individual oscillators and the resulting reorganization of the interaction network can stabilize anti-synchronization. 

We observe a rich variety of dynamical and thermodynamic phases and focus here on anti-synchronized states, which we find to emerge in systems containing hundreds of Brownian oscillators. In particular, we show that disordered, fluid-like anti-synchronized states can spontaneously self-assemble and that their stability is sustained by the dynamic  reorganization of the interaction network. 

\section{Methods}

We perform Langevin dynamics simulations of a two-dimensional system consisting of $N$ Brownian oscillator particles with mass $m$, center-of-mass positions ${\bf r}_i(t)$ and (internal) phase angles $\theta_i(t)$ at time $t$ for $i=1,\cdots,N$. Newton's equation of motion for the position ${\bf r}_i$ of particle $i$ is given by
\begin{equation}
    \label{eq:langevin}
    m \partial_t^2\bm{r}_i = -\gamma \partial_t \bm{r}_i -   \sum_{j\neq i}  \bm{ \nabla }_{\bm{r}_i} U(r_{ij}, \theta_{ij}) +\bm{\xi}_i(t),
\end{equation}
where $\gamma$ is the viscous friction coefficient and $U(r_{ij},\theta_{ij})$ the pair potential between particles $i$ and $j$ at distance $r_{ij} = |\textbf{r}_i - \textbf{r}_j|$ and phase difference $\theta_{ij} = \theta_i - \theta_j$. The final term $\bm{\xi}_i(t)$ represents the stochastic force arising from collisions with the solvent at temperature $T$, which is modeled as Gaussian white noise with zero mean $\langle \bm{\xi}_i\rangle=0$ and variance  $\langle \xi_{i\alpha}(t)\cdot\xi_{j\beta}(t')\rangle = 2\gamma k_BT \delta_{ij}\delta_{\alpha\beta}\delta(t-t')$, where $\alpha$ and $\beta$ denote Cartesian components and $k_B$ the Boltzmann constant. 

Inspired by Ref. \citenum{OKeeffe2017}, we consider the pair potential between particle $i$ and $j$ to depend not only on the interparticle distance $r_{ij}$ but also on the relative oscillator phase $\theta_{ij}$. To be explicit, we focus on the Lennard-Jones-type form
\begin{equation}
    U(r_{ij}, \theta_{ij}) = 4\varepsilon \left( \left( \frac{\sigma}{r_{ij}}\right)^{12} \hspace{-3mm} - (1+\delta \cos \theta_{ij})  \left( \frac{\sigma}{r_{ij}}\right)^{6}\right), 
    \label{eq:uij}
\end{equation}
where $\varepsilon$ sets the interaction strength, $\sigma$ is the particle diameter, and $\delta\in(-1,1)$ is a dimensionless parameter that couples the strength of the pairwise attractions and the phase difference. By restricting $-1 < \delta < 1$ we ensure that $1+\delta \cos\theta_{ij}$ remains positive for all phase differences, i.e. that the $r_{ij}^{-6}$ contribution remains attractive with well depth $\varepsilon_w(\theta_{ij})=\varepsilon(1+\delta\cos\theta_{ij})^2$. Thus, for $\delta=0$ the potential reduces to the standard Lennard-Jones potential with well depth $\varepsilon$,  independent of oscillator phase. For $\delta > 0$, however, the attraction is strongest for $\cos\theta_{ij}=1$ (so for particles with the same phases), while for $\delta < 0$, the attraction is strongest for $\cos\theta_{ij}=-1$ (so for particles with opposite phases).

The dynamics of the oscillator phases is assumed to be overdamped, such that phase $\theta_i$ of oscillator $i$ evolves according to the Kuramoto-inspired equation of motion
\begin{equation}
    \partial_t \theta_i = \omega - \frac{K}{\tau_{MD}} \sum_{j\neq i}\left( \frac{\sigma}{r_{ij}}\right)^{6} \sin(\theta_{ij}) + \sqrt{2D_r} \zeta_i, 
    \label{eq:kuramoto}
\end{equation}
where $\omega$ is the natural frequency of the oscillators and $K$ the strength of the Kuramoto-like phase-phase coupling. Because we take the natural frequencies of all the oscillators to be identical, we could have set $\omega=0$ without loss of generality. However, for visualization purposes we set $\omega=1/\tau_{MD}$, where the molecular dynamics time scale $\tau_{MD}=\sigma(m/\varepsilon)^{1/2}$ is the ratio of the natural length and velocity scale of the oscillators. In Eq.(\ref{eq:kuramoto}), $D_r$ is the (rotational) diffusion constant of the phases that, unless stated otherwise, is set to zero for convenience, and $\zeta_i$ is Gaussian white noise. Unlike the standard   Kuramoto model \cite{Kuramoto1975, Kuramoto1984}, the phase-phase coupling in Eq.(\ref{eq:kuramoto}) is spatially weighted: the phase-phase coupling between the pair $i$ and $j$ decays as $r_{ij}^{-6}$. We do not normalize the interaction term by the number of neighbors, so the total phase-phase coupling experienced by a particle depends on its local coordination and density, where we note that even with a vanishing noise term $\zeta_i=0$ in Eq.(\ref{eq:kuramoto}) the dynamics of the phases is stochastic rather than deterministic due to the coupling with the positions.

In this study, we (mostly) initialize systems of $N=16\times16=256$ particles on a square lattice and assign them randomized initial velocities $\partial_t{\bf r}_i$ and phases $\theta_i$, unless noted otherwise. We integrate the Langevin equation (\ref{eq:langevin}) using the BAOAB scheme \cite{Leimkuhler2013} and the overdamped phase dynamics of Eq.(\ref{eq:kuramoto}) using the forward Euler method.  

\begin{figure*}
    \centering 
    \includegraphics[]{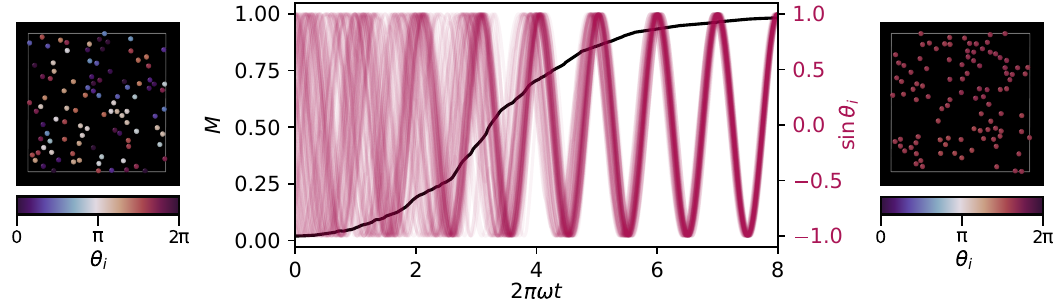}
    \caption{Time dependence of the synchronization order parameter $M$ (black) for a system of $N=100$ Brownian oscillators at reduced temperature ${k_B T}/\varepsilon=1$, packing fraction $\eta=0.1$, phase-phase coupling strength $K=1$, and phase-attraction coupling strength $\delta=0$. The time dependence of the phases of the individual oscillators are shown as  $\sin\theta_i$ (red) on the right axis. The left snapshot shows a representative (random, unsynchronized) initial configuration and the right one a typical (synchronized) final configuration, where particles are colored according to their oscillator phases $\theta_i$, as indicated by the color bars.}
    \label{fig:sync}
\end{figure*}

As mentioned already, at $\delta = 0$ our model reduces to the standard 
Lennard-Jones (LJ) system, whose phase diagram has been extensively studied \cite{Smit1991, Li2020}. The phase-dependent perturbation proportional to $\delta$ may, however, substantially change the system's phase behavior. Note that we use the term {\em phase diagram} to refer to thermodynamic phases, such as gas, gas-liquid phase  coexistence, and solid phases. We use {\em state diagram} to describe states characterized by  the oscillator phases $\theta_i$. For a fixed relative phase $\theta_{ij}$, the interaction potential between particle $i$ and $j$ in Eq. (\ref{eq:uij}) can be interpreted as a Lennard-Jones potential with  a phase-dependent well depth $\varepsilon_w(\theta_{ij}) = \varepsilon(1+\delta\cos\theta_{ij})^2$ for $|\delta| \leq 1$. Unlike in a standard LJ system, where all pairs share the same well depth, particles in our model can experience different interaction strengths depending on their relative phases. Consequently, at the same physical temperature $T$, synchronized and opposed-phase pairs correspond to different effective reduced temperatures and may encounter phase boundaries under different conditions. 

A synchronized pair of particles, for which  $\theta_{ij}=0$,  experiences an  effective reduced temperature  
\begin{equation}
    \label{eq:Tsync}
    \frac{k_BT^{\rm sync}_{\rm eff}}{\varepsilon} = \frac{1}{(1+\delta)^2} \frac{k_BT}{\varepsilon}. 
\end{equation}
By contrast, an opposed-phase pair of particles, for which $\theta_{ij}=\pi$, experiences 
 \begin{equation}
    \label{eq:Tanti-sync}
    \frac{k_BT^{\rm opp}_{\rm eff}}{\varepsilon} = \frac{1}{(1-\delta)^2} \frac{k_BT}{\varepsilon}. 
\end{equation} 
In states with a distribution of phase differences, such as randomly phased or anti-synchronized states, the  corresponding effective reduced temperatures fall between these two limits.

Here we consider reduced temperatures ${k_BT}/\varepsilon$ ranging from  $0.6$ to $1.2$ at overall packing fractions $\eta=0.1$ and $0.3$. In the standard  Lennard-Jones phase diagram, these state points lie outside the gas-liquid coexistence region \cite{Li2020}. We focus on  this regime because for $\delta\neq 0$ the oscillator phase influences the interaction well depth and, consequently, the effective reduced temperature. Depending on the oscillator state, this shift may move the effective state point across the binodal, and thereby alter the system's thermodynamic phase behavior.

\section{Results}
Synchronization in spatially fixed Kuramoto oscillator networks has been widely studied. Here,  we consider  Brownian oscillators, whose phase dynamics are coupled to particle motion, and examine both their  oscillator state and  thermodynamic phase behavior. We identify not only parameter regimes  of global  synchronization and anti-synchronization,  but also local versions of (anti-)synchronization and absence of any ordering. We explore this (anti-)synchronization behavior by varying the packing fraction at $\eta$, the reduced temperature $k_BT/\epsilon$, the phase-phase coupling $K$, and the phase-attraction coupling $\delta$. 

\subsection{Synchronization} 
To obtain an initial picture  of the synchronization dynamics without phase-attraction coupling, we simulate a relatively small system of only $N=100$ Brownian particles equipped with oscillators. We set $\delta=0$, recovering standard Lennard-Jones interactions, and use  phase-phase coupling strength of $K=1$ and a fairly high reduced temperature of ${k_BT}/\varepsilon = 1$,  well  above the gas-liquid phase coexistence  temperature at this density.  We initialize the system in a disordered fluid state, with a random distribution of oscillator phases, and run the  simulation  for eight intrinsic oscillation periods $(2\pi\omega)^{-1}$. The left and right panels of 

Fig.~\ref{fig:sync} show the particle positions  
 at the beginning and end of the simulation, respectively. The particles are colored according to their oscillator phases $\theta_i$, as indicated by the color bars. The final snapshot shows that the system remains in the disordered gas phase throughout the entire simulation, as expected at this temperature. In contrast, the oscillator phases evolve from the initially disordered distribution  toward  synchronization, with  all phases $\theta_i$ eventually becoming equal. This synchronization process is further quantified by the $N=100$ red curves in the central panel of Fig.~\ref{fig:sync}, which show the time dependence of $\sin\theta_i$ for each oscillator $i=1,\cdots,N$. Clearly,  synchronization emerges within a few intrinsic oscillation periods, despite the absence of a fixed interaction network of oscillator phases; the network reorganizes continuously due to the mobility of the  particles, while  the phase-mediated interactions are relatively weak because of the low particle density. We quantify the degree of global synchronization using the synchronization order parameter 
\begin{equation}\label{eq:M}
    M =  \frac{1}{N} \bigg| \sum_{j=1}^N e^{i\theta_j} \bigg|,
\end{equation}
where $i$ is the imaginary unit and the summation runs over all $N$ particles. The order parameter satisfies $0\leq M \leq 1$, with $M\simeq 0$ for a disordered  distribution of oscillator phases and 
$M=1$ for perfect synchronization. The black curve in Fig. \ref{fig:sync} shows the time dependence of $ M$. The steady increase of  $M$ from approximately zero towards unity confirms the progressive synchronization of the oscillators.

\subsection{Oscillator state diagram}
\begin{figure*}
    \centering
    \includegraphics[]{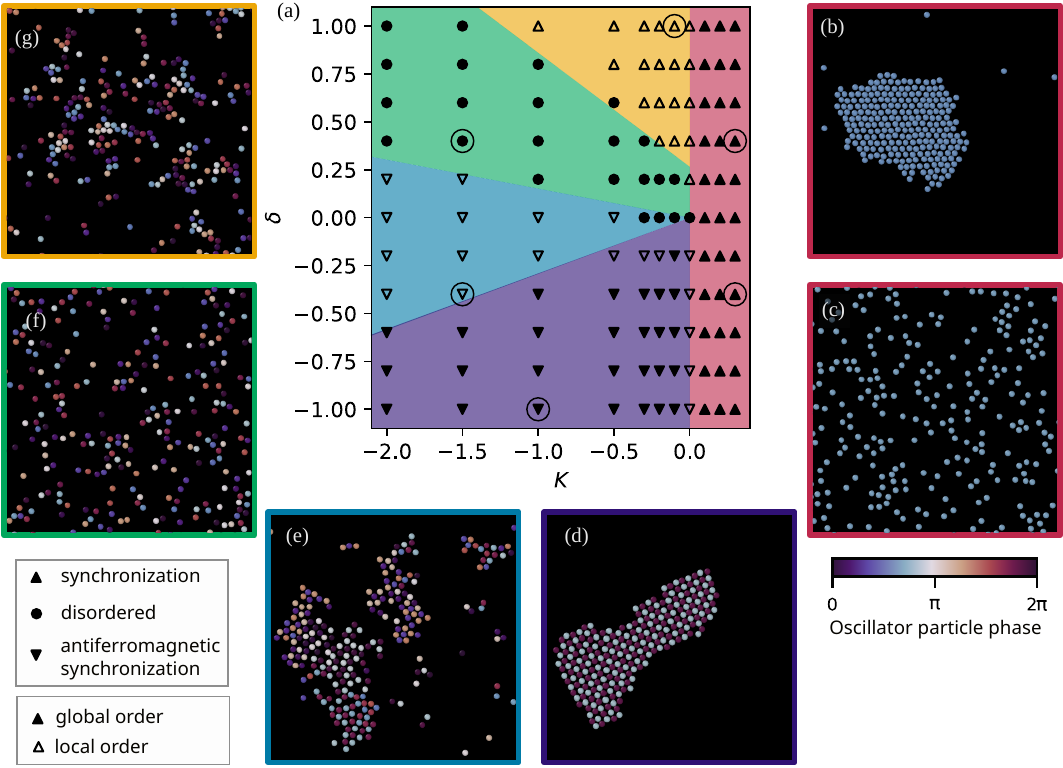}
    \caption{(a) Oscillator state diagram  at $k_BT/\varepsilon = 0.6$ and packing fraction $\eta=0.1$ as a function of phase-phase coupling strength  $K$ and phase-attraction coupling strength $\delta$. Five distinct regions are identified using local and global order parameters (see Methods). (b-g) Representative configurations at selected state points: (b) $K=0.3$, $\delta=0.4$, synchronized hexagonal  crystal; (c) $K=0.3$, $\delta=-0.4$, synchronized gas; (d) $K=-1$, $\delta=-1$, anti-ferromagnetic, anti-synchronized square crystal; (e) $K=-1.5$, $\delta=-0.4$, locally anti-synchronized clusters;  (f) $K=-1.5$, $\delta=0.4$, disordered fluid without synchronization or anti-synchronization; and (g) $K=-0.1$, $\delta=1$, locally synchronized clusters. Snapshots are rendered using Ovito \cite{Stukowski2009}. }
    \label{fig:phasediagram}
\end{figure*}

To investigate the coupling of the oscillator state and the thermodynamic phase  behavior, we perform simulations of $N=256$ particles equipped with oscillators over a range of phase-phase coupling strengths $K$ and phase-attraction coupling strengths $\delta$  at a fixed reduced supercritical temperature of ${k_B T}/\varepsilon = 0.6$ and packing fraction $\eta=0.1$. The resulting oscillator state diagram is shown in Fig. \ref{fig:phasediagram}(a), where the different colors and symbols represent several regimes of synchronization (triangle-up), anti-synchronization (triangle-down), and disordered (bullet) on global (filled symbols) and local (open symbols) scales. The diversity of states is particularly rich for $K<0$, which favors anti-synchronization through phase-phase coupling, which is competing with  a tendency to synchronize at phase-attraction couplings $\delta>0$ whereas the anti-synchronization is supported by $\delta<0$. At positive phase-phase coupling, $K>0$, global synchronization dominates for all $\delta$'s considered here.

We consider a system globally synchronized ($\blacktriangle$) when the synchronization order parameter as defined in Eq.(\ref{eq:M}) satisfies $M>0.5$. To characterize the degree of global anti-synchronization, we use the tensorial order parameter
\begin{equation}\label{eq:Q}
    Q_{\alpha \beta} = \frac{1}{N}\sum_j \frac{3}{2} \left( u^j_\alpha u^j_\beta - \frac{1}{3} \delta_{\alpha\beta}\right),
\end{equation}
where $\textbf{u}^j = (\cos(\theta_j), \sin(\theta_j), 0)^T$ is the orientation vector of  oscillator $j$ in  two-dimensional space, and $\delta_{\alpha\beta}$ is the Kronecker delta. The tensor order parameter is analogous to the nematic order parameter used for liquid crystals. However, because the principle director can rotate over time, directly time-averaging the tensor may obscure the degree of orientational order. We therefore  calculate the tensor $Q_{\alpha\beta}$ and its largest (positive) eigenvalue $S\in[0,1]$ at every time step, and calculate its time-average $\langle S\rangle_t$ over the simulation. We classify a state as globally anti-synchronized when  $\langle S\rangle_t>0.5$.
We also measure local phase order $m_\ell$, which is a measure for the degree of (anti)synchronization of particles with their direct neighbors, by calculating the distance-weighted phase correlation between pairs of particles
\begin{equation}
    m_{\ell} = \frac{\sum_j \sum_{k\neq j} \left(\frac{\sigma}{r_{jk}}\right)^6 \cos(\theta_{jk})}{\sum_j \sum_{k \neq j} \left(\frac{\sigma}{r_{jk}}\right)^6}.
\end{equation}
Here, the sum runs over all particle pairs $j$ and $k$, and the distance-dependent factor weighs nearby pairs more strongly. Positive values indicate a net tendency toward similar phases of nearby particles (local synchronization), whereas negative values indicate a net tendency toward opposed phases for neigboring oscillators. A small $m_\ell$ near zero indicates little net local phase correlation. We classify a state as locally synchronized and anti-synchronized when $|\langle m_l\rangle_t| > 0.3$, with the sign distinguishing the two cases.

With these order parameters and criteria at hand we return to Fig. \ref{fig:phasediagram} and observe five qualitatively distinct regimes. As we saw before, for positive phase-phase coupling strengths, $K>0$, the oscillators synchronize regardless the values of the phase-attraction coupling strengths $\delta$. This is consistent with previous studies of oscillator models \cite{Strogatz2000, OKeeffe2017}. As $\delta$ increases for $K>0$, the effective temperature of synchronized particle pairs decreases as we saw in Eq.(\ref{eq:Tsync}), and as it falls below the melting point, the system shows globally synchronized coexistence of a dilute gas-like phase and a crystal-like structure, as shown in Fig. \ref{fig:phasediagram}(b), where we note that the gas and the crystal share the same phase.  For lower and negative values of $\delta$, as shown in Fig. \ref{fig:phasediagram}(c), we observe a globally synchronized homogeneous gas-like structure similar to that of Fig. \ref{fig:sync}. Thus, for all $K>0$ that we consider we observe full global synchronization.

\begin{figure*}
    \centering 
    \includegraphics[]{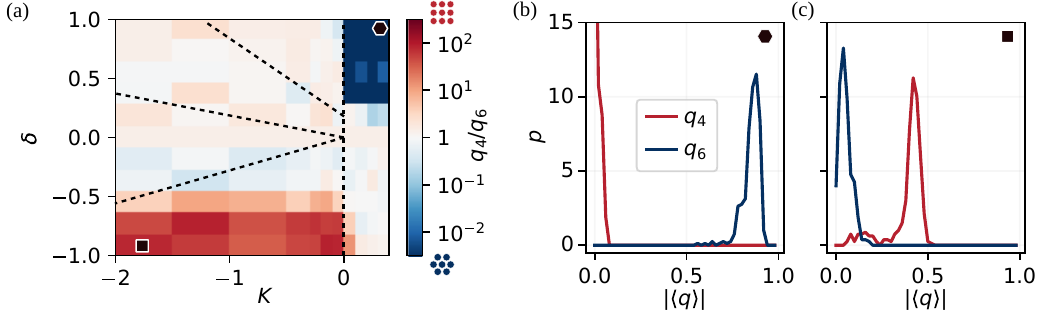}
    \caption{(a) Ratio of the orientational bond order parameters $q_4/q_6$ as a function of the phase-phase coupling strength $K$ and phase-attraction coupling strength $\delta$ at reduced temperature ${ k_BT}/\varepsilon=0.6$ and packing fraction $\eta=0.1$. High values indicate predominantly square  symmetry, whereas low values indicate predominantly hexagonal symmetry. Dashed lines indicate the approximate boundaries between the distinct state regions shown in Fig. \ref{fig:phasediagram}. (b-c) Normalized probability distributions $p(|\langle q_4\rangle|)$ and $p(|\langle q_6\rangle|)$  at (b) $K=0.3$, $\delta=1$, and (c) $K=-2$, $\delta=-1$. }
    \label{fig:bondorder}
\end{figure*}

Interestingly, for $K<0$, we observe four distinct regimes, depending on the phase-attraction coupling $\delta$. At deeply negative values of $\delta$, the system forms an anti-ferromagnetically ordered, anti-synchronized state, shown in the purple region of Fig. \ref{fig:phasediagram}(a) and in Fig. \ref{fig:phasediagram}(d). In this parameter regime the oscillators demix into an extremely dilute gas phase that coexists with a densely packed checkerboard-like square crystal, with neighboring oscillators in opposite phases. In other words, the two phase populations of oscillators in the crystal oscillate at the same frequency $\omega$ but with a phase difference of $\pi$. The square lattice supports this checkerboard arrangement, which  seems to be the most stable way to accommodate such an anti-ferromagnetic state globally.   
At less negative values of $\delta$ (the blue region in Fig. \ref{fig:phasediagram}(a) and the snapshot in Fig. \ref{fig:phasediagram}(e)), oscillators remain locally anti-synchronized with their neighbors, however, the long-range global anti-ferromagnetic order is lost while the density of the condensed clusters is lower compared to the dense crystal in Fig. \ref{fig:phasediagram}(d). The  system instead forms  local clusters of anti-phase-synchronized oscillators that are not (anti-)synchronized with neighboring clusters, as shown in Fig. \ref{fig:phasediagram}(e). This behavior is consistent with studies of Kuramoto networks, corresponding to the $\delta=0$ limit of our model. These studies found  that  anti-synchronization is more readily sustained in small systems, whereas its persistence in larger networks generally requires a specific network connectivity; otherwise, the oscillator phases tend to become disordered \cite{Tsimring2005}. Similarly, in our system, a weak phase-attraction coupling $\delta$ allows, for $K<0$, local anti-synchronization but is insufficient to sustain global anti-synchronized order.

For $K<0$ and very large positive values of $\delta$, however, we observe the opposite behavior: neighboring oscillators become locally synchronized despite $K<0$, which favors anti-synchronization (Fig. \ref{fig:phasediagram}(g)). In this regime, phase-dependent interactions favor bonding between particles with similar phases, forming locally synchronized clusters. Thus, for $K<0$ and $\delta>0$ the interactions compete: the direct phase-phase coupling favors  anti-synchronization, whereas the phase-dependent particle-particle attractions  favor binding of particles with similar oscillator phases.  At intermediate positive values of $\delta$, neither tendency dominates, and the system is fully disordered, with no local nor global phase order (Fig. \ref{fig:phasediagram}(a,f)).

The state diagram in Fig. \ref{fig:phasediagram} was obtained at the single thermodynamic state point characterised by temperature ${k_BT}/\varepsilon = 0.6$ and packing fraction $\eta=0.1$. We also examine the effects of temperature and packing fraction on  the oscillator states in Fig. \ref{fig:SI1} in the Supplementary Information (SI). We observe only small differences, suggesting that the oscillator state depends only weakly on the thermodynamic state point over the range studied.

\subsection{Thermodynamic phases}

\begin{figure*}
    \centering 
    \includegraphics[]{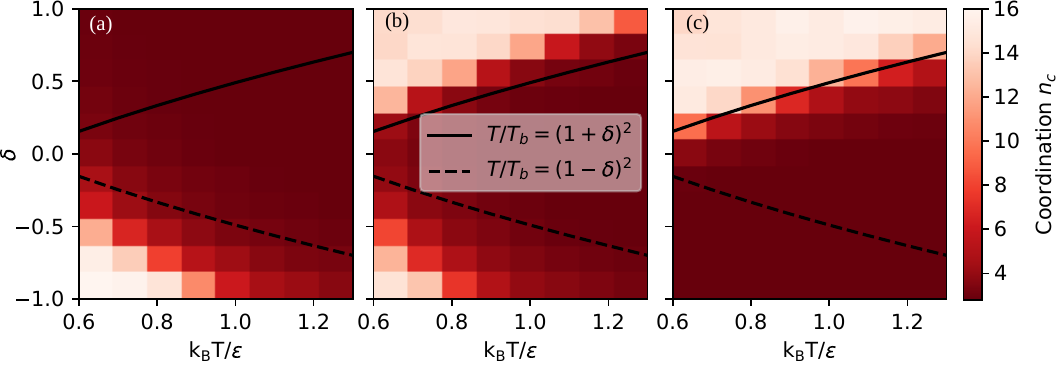}
    \caption{Coordination number $n_c$, defined as the number of particles within a distance of $2.5 \sigma$, as a function of phase-attraction coupling strength $\delta$ and temperature ${k_BT}/\varepsilon$, for phase-phase coupling strength (a) $K=-0.3$, (b) $K=0$, and (c) $K=0.3$. The effective binodals where the effective temperatures of Eq. (\ref{eq:Tsync}) (solid) and Eq. (\ref{eq:Tanti-sync}) (dashed) equal the binodal temperature at $\eta=0.1$ are shown in black. }
    \label{fig:coordination}
\end{figure*}

The oscillator state diagram in Fig. \ref{fig:phasediagram}(a) reveals how the phase-phase coupling $K$ and the phase-attraction coupling $\delta$ 
affect the collective behavior of the oscillators. The representative configurations in Figs. \ref{fig:phasediagram}(b)-(g) show that these oscillator parameters also affect the structural organization of the embedding particles, which show different thermodynamic phases at the same global temperature and packing fraction.  

For instance, in Figs. \ref{fig:phasediagram}(b) and (d) we observe crystalline order, whereas Fig. \ref{fig:phasediagram}(c) shows  a gas-like phase at the same temperature and packing fraction. To study the crystalline order as a function of oscillator parameters we calculate the two-dimensional bond-orientational order parameters $q_n$  \cite{VanDerMeer2015}, given for integer $n$ by
\begin{equation}
    q_n = \bigg|\frac{1}{N_b}\sum_{(j,k)\in {\cal B}} e^{i n \psi_{jk}} \bigg|,
\end{equation}
where ${\cal B}$ is the set of neighboring particle pairs $j$ and $k$ defined by $r_{jk}<1.4\sigma$, and $N_b$ is the number of such pairs, $i$ is the complex number, and $\psi_{jk}$ is the angle between the bond connecting particles $j$ and $k$ and the $x$-axis. We focus on $q_4$  and 
$q_6$, which quantify fourfold and sixfold orientational order, respectively.

We plot the ratio $q_4/q_6$ as a function of $\delta$ and $K$ at temperature  ${k_BT}/\varepsilon=0.6$ and packing fraction $\eta=0.1$ in Fig. \ref{fig:bondorder}(a). We identify two regions of pronounced crystalline order. In the synchronization  regime for $K>0$ and approximately $\delta\geq0.4$, indicated by the blue part of Fig. \ref{fig:bondorder}(a), we observe large values of $q_6$, indicating predominantly hexagonal, sixfold bond-orientational order in the particle configurations.  This observation is further supported by Fig. \ref{fig:bondorder}(b), which shows the full probability distributions of both $q_6$ (blue) and $q_4$ (red) at a representative state point in this region. It shows that the $q_6$ distribution is shifted to substantially higher values than the $q_4$ distribution. By contrast, in the anti-synchronized regime, for  $\delta\leq-0.6$ and $K<0$ as indicated by red in Fig. \ref{fig:bondorder}(a), the bond orientations exhibit pronounced fourfold, square symmetry, which is again confirmed by the peak location of the probability distributions of $q_4$ (red) and $q_6$ (blue) in this parameter regime as shown in Fig. \ref{fig:bondorder}(c).  

The emergence of distinct crystal structures as the phase-coupling strength $K$ varies is striking from a thermodynamic perspective and highlights a strong coupling between oscillator organization and  crystal structure. A conventional two-dimensional Lennard–Jones system forms only a stable hexagonal crystal, which maximizes the number of attractive nearest-neighbor bonds. In our model, negative phase-coupling strengths, $K<0$, favor opposite phases between neighboring oscillators. A square lattice can accommodate this preference through  a checkerboard-like arrangement of alternating oscillator phases. By contrast, the geometry of an hexagonal  lattice frustrates anti-synchronization because not all nearest-neighbor pairs can be  out of phase. Consequently, the coupling between interaction strength and oscillator phase, controlled by $\delta$, can destabilize the conventional hexagonal order and promote the formation of a square-lattice phase.

It is also worth noting that the regions of crystalline order as identified in Fig. \ref{fig:bondorder}(a) are relatively small and do not span the entire regions of global (anti-)synchronization denoted by the red and purple regions in the state diagram of Fig. \ref{fig:phasediagram}(a). The dashed lines in Fig. \ref{fig:bondorder}(a) indicate the approximate boundaries between the different oscillator states. For $K>0$, hexagonal crystalline order emerges only above a threshold value of approximately  $\delta>0.4$. Similarly, for $K<0$, square crystalline order emerges only below a threshold value of approximately $\delta<-0.6$. Anti-synchronization is also observed in the state diagram at less negative values of $\delta$, but these states do not exhibit clear square or hexagonal order, which is probably connected to the relatively low local density in this regime.

We therefore extend our analysis beyond bond orientational order and examine  the local density of particles as a function of $\delta$ and temperature ${k_BT}/\varepsilon$, for several values of $K$ at $\eta=0.1$. As a measure of local density, we calculate the coordination number, defined as the average number of neigbouring particles within a center-to-center distance of $2.5\sigma$. The results for $K=-0.3$, $K=0$, and $K=+0.3$ are presented in Fig. \ref{fig:coordination}. We also plot two lines denoting  where the effective reduced temperatures defined in Eqs.~(\ref{eq:Tsync}) and (\ref{eq:Tanti-sync}) are equal to the binodal temperature $T_b$ of the two-dimensional Lennard-Jones fluid, which at $\eta=0.1$ equals   $k_BT_b/\varepsilon = 0.45$ \cite{Li2020}. As expected, Fig. \ref{fig:coordination}(c) for $K>0$ shows that the  local density is high for $\delta>0$ if $T_{\rm eff}^{\rm sync}<T_b$.
This is consistent with the nucleation of  dense phases when the effective temperature of a homogeneous synchronized system  crosses the binodal. For $K<0$ (Fig. \ref{fig:coordination}(a)), we observe higher local densities if $T_{\rm eff}^{\rm opp}<T_b$, i.e. below the effective binodal line for anti-synchronized particles. 
Here, the correspondence is less clear as high local densities occur only in the far-left corner of the parameter space, while broad regions (between the high density phase and the binodal) correspond to intermediate coordination numbers. These values are substantially below the value  expected for the fluid phase, with approximately $n_c=14$ at an overall packing fraction of $\eta=0.1$ \cite{Li2020}, but remain higher than the coordination number of a gas phase. 

\begin{figure}
    \centering
    \includegraphics[width=\linewidth]{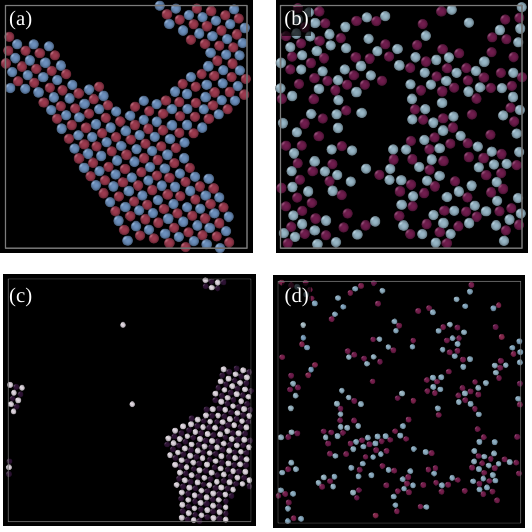}
    \caption{Representative configurations for a system of $N=256$ particles with phase-phase coupling strength $K=-2$ and phase-attraction coupling strength $\delta=-1$, at (a) reduced temperature ${k_BT}/\varepsilon=0.6$ and packing fraction $\eta=0.3$, (b) ${ k_BT}/\varepsilon=1.2$ and $\eta=0.3$, (c) ${k_BT}/\varepsilon=0.6$ and $\eta=0.1$, and (d) ${k_BT}/\varepsilon=1.2$ and $\eta=0.1$.}
    \label{fig:snapshot}
\end{figure}
\begin{figure*}
    \centering
    \includegraphics[width=\linewidth]{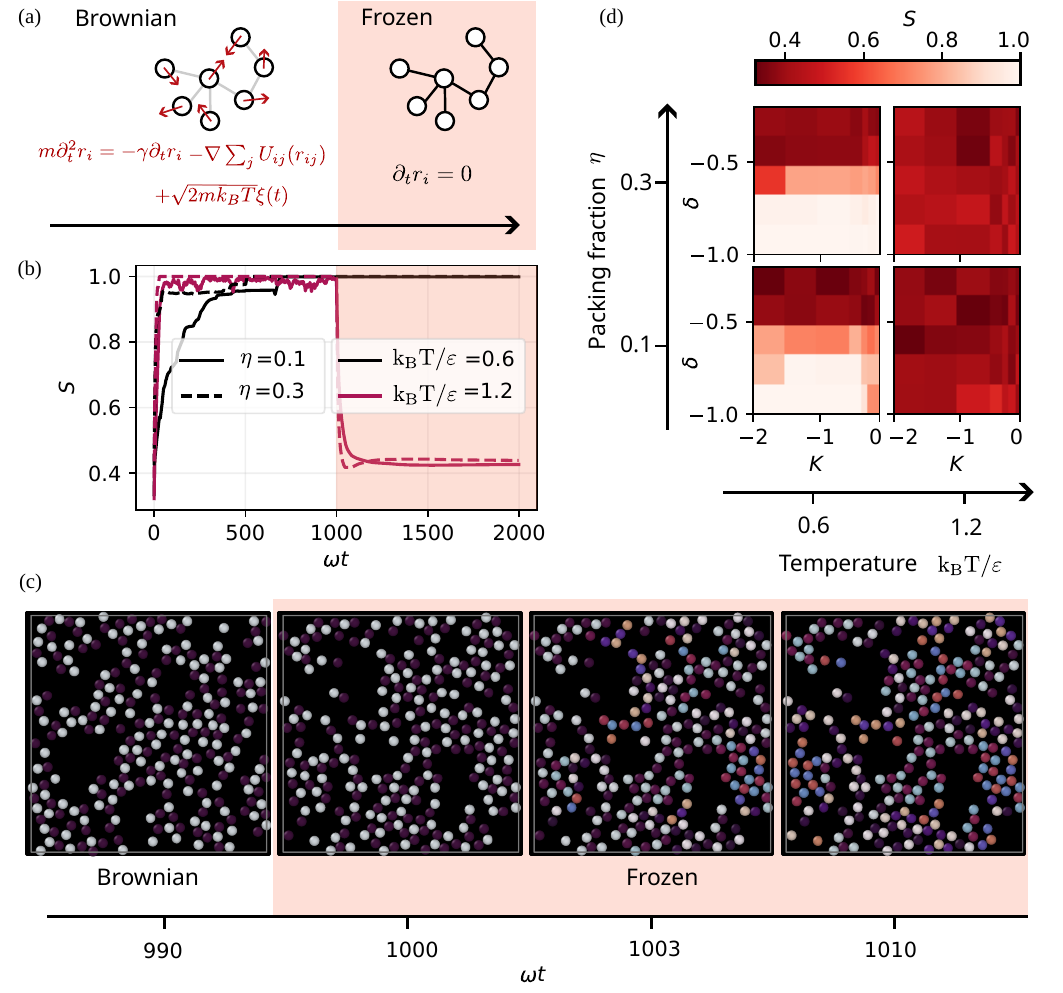}
    \caption{Stability test of the  anti-synchronized state.  (a) Schematic of the simulation protocol: particles  first undergo  Brownian motion according to  Eq. (\ref{eq:langevin}). Their positions are then frozen, fixing the nodes of the interaction network,  while the phases of the oscillators continue to evolve according to the Kuramoto-like dynamics in Eq.~(\ref{eq:kuramoto}).   (b) Global anti-synchronization order parameter $S$ as a function of time for different packing fractions $\eta$ (dashed and solid lines) and temperatures ${k_B T}/\varepsilon$ (red and black lines), where the spatial dynamics is frozen at $\omega t=1000$. Simulations were performed at $\delta=-1$, with results averaged over  $K\in[-2, -0.5]$ and five runs with different initial  configurations per state point. (c) Representative configurations from a  single simulation at times around the freezing time $\omega t=1000$, for phase-attraction coupling strength $\delta=-1$, phase-phase coupling strength $K=-2$, packing fraction $\eta=0.3$, and reduced temperature ${k_BT}/\varepsilon=1.2$. (d) Final values of the global anti-synchronization order parameter $S$ after freezing, as a function of $\delta$ and $K$, for different packing fractions $\eta$ and temperatures ${k_BT}/\varepsilon$.}
    \label{fig:freeze}
\end{figure*}
The  anti-synchronized states with relatively low coordination numbers observed in Fig. \ref{fig:coordination}(a) are surprising from both dynamical and thermodynamic perspectives, since global anti-synchronization is not generally expected to persist in large, disordered Kuramoto networks.
In order to gain some more insight into the emergence of possible global anti-synchronized structures we perform additional simulations in the anti-synchronization regime at fixed $K=-2$ and $\delta=-1$, at two packing fractions $\eta=0.1$ and $\eta=0.3$ and two temperatures $k_BT/\epsilon=0.6$ and $k_BT/\epsilon=1.2$.  
Fig. \ref{fig:snapshot} shows four representative snapshots of these four state points, in (a) and (b) for the high packing fraction $\eta=0.3$ at low and high temperatures $k_BT/\epsilon=0.6$ and $1.2$, respectively, and in (c) and (d) for $\eta=0.1$ at the same lower (c) and the higher (d) temperature. The antiferromagnetic square crystal structures in the low-temperature snapshots of Figs. \ref{fig:snapshot}(a) and (c) are very similar to that in Fig. \ref{fig:phasediagram}(d), including the coexistence with an extremely dilute gas phase and a high coordination number. This is in contrast to the high-temperature snapshots of  Figs. \ref{fig:snapshot}(b) for $\eta=0.3$ and (d) for $\eta=0.1$, which both reveal a completely different, gel-like structure, with a relatively low coordination number that, perhaps surprisingly, nevertheless supports global anti-synchronization. Moreover, the open structure in Figs. \ref{fig:snapshot}(b) and (d) is almost space-filling, or in any case much less phase-separated than the cases of gas-crystal phase coexistence shown in Figs. \ref{fig:snapshot}(a) and (c). 

\subsection{Stability and reorganization of anti-synchronized states}

To investigate how Brownian reorganization affects the stability of   anti-synchronized states, we perform simulations in which the motion of  particles is frozen at a final time $\tau_f$ after the beginning of the simulation. Thus, at times before $\tau_f$, the particle and oscillator dynamics is governed  by Eqs. (\ref{eq:langevin}) and (\ref{eq:kuramoto}), respectively, as described above.  At times after  $\tau_f$, we freeze all particle positions to ${\bf r}_i(\tau_f)$ and set their velocities to zero while
the oscillator phases continue to evolve according to  Eq. (\ref{eq:kuramoto}). This procedure, which is illustrated in Fig. \ref{fig:freeze}(a), effectively turns the system into a Kuramoto network with fixed couplings determined by $K$ and by the particle positions at $\tau_f$.  To ensure that the frozen  system does not get kinetically trapped in a metastable state  or  in an unstable fixed point, we set the rotational diffusion constant of the oscillator phases to a small but finite value $D_r\tau_{MD}=5\cdot10^{-7}$.

We perform simulations over a range of thermodynamic parameters, including the packing fraction $\eta$ and temperature ${k_BT}/\varepsilon$, with a focus on   the anti-synchronization regime $K\in[-2, -0.1]$ and $\delta \in [-1, 0)$. For the four state points considered in Figs. \ref{fig:snapshot}(a)-(d), and for $\omega\tau_f=1000$,  we plot in Fig. \ref{fig:freeze}(b) the time dependence of the global nematic order parameter $S$, which is the largest eigenvalue of the tensor $Q$ of Eq. (\ref{eq:Q}). Here we  averaged over several couplings $K\in[-2, -0.5]$, where we note that the time evolution for each individual coupling is virtually identical to that of the average.  
For $0<t<\tau_f$, we observe strong anti-synchronization in Fig. \ref{fig:freeze}(b),  with $S$ approaching unity at both high and low temperatures and  packing fractions. This is fully consistent with the global anti-synchronization in the crystalline (low-$T$) and gel-like (high-$T$) structures observed in Figs. \ref{fig:snapshot}(a)-(d) and with the relatively high coordination numbers in Fig. \ref{fig:coordination}(a) in this parameter regime. However, for $t>\tau_f$, so after freezing the spatial coordinates, Fig. \ref{fig:freeze}(b) shows that $S$, and thus the degree of anti-synchronization, rapidly decreases from $S\simeq 1$ down to $\simeq 0.4$ in the high-temperature gel-like cases of ${k_BT}/\varepsilon=1.2$ for both the lower and the higher packing fraction.  
By contrast, in the crystalline states at low temperature, ${ k_BT}/\varepsilon=0.6$,  the anti-synchronized phase remains stable since the order parameter remains at the high level $S\simeq 1$ for both $\eta=0.1$ and 0.3.

For parameter settings $K=-2$, $\delta=-1$, $\eta=0.3$, and $k_BT/\epsilon=1.2$, 
representative configurations of a single simulation undergoing this transition are shown in Fig. \ref{fig:freeze}(c). Before freezing, during the  Brownian phase of the simulation, the system is globally anti-synchronized in an  open, gel-like structure.  After $t=\tau_f$, the global anti-phase synchrony is seen to be lost within approximately $10 \omega^{-1}$. Local anti-synchronized order, however, appears to remain largely intact, even as global order disappears. In Fig. \ref{fig:freeze}(d), we plot the steady-state anti-synchronization order parameter $S$ in the frozen system   as a function of $\delta$ and $K$, again for both the higher and lower packing fractions and temperatures. At ${ k_BT}/\varepsilon=0.6$, we observe that high global anti-synchronization persists after particle motion is frozen at both packing fractions $\eta=0.1$ and $\eta=0.3$, provided $\delta$ is sufficiently negative. These regions coincide exactly  to those in the state diagram where the particles form crystalline structures. We thus conclude that, as expected, a crystalline square lattice can support a global anti-ferromagnetic-like anti-synchronized state, even when particle motion is arrested. By contrast, at the higher temperature ${ k_BT}/\varepsilon=1.2$, Fig. \ref{fig:freeze}(d) shows for both low and high packing a reduction to $S\lesssim0.5$, such that global anti-synchronization does not persist after freezing in the disordered,  gel-like structure. In this regime, anti-synchronization is apparently sustained only while  Brownian motion allows the particles to  diffuse through the structure.

These simulations, in which particle motion is arrested, provide insight into the origin of stability in disordered anti-synchronized states. Our results indicate that particle motion is necessary to sustain global anti-synchronization in these systems. These spatially disordered yet anti-synchronized states appear to rely on continuous local structural rearrangements to maintain global order, facilitated by feedback between oscillator phases and attractive interactions. As local anti-phase order weakens, the associated bonds weaken, allowing particle configurations that destabilize anti-synchronization to dissolve in favor of a local environment that better supports anti-synchronization.

\section{Summary and discussion}

In summary, we have performed simulations of two-dimensional systems  of Brownian particles,  each equipped with an embedded oscillator. We show that position-dependent phase-phase couplings and phase-dependent particle-particle attractions give rise to a rich state diagram with distinct oscillator states and thermodynamic phases that depend on the synchronization characteristics. We  identified five distinct regimes with varying degrees of global and local synchronization and anti-synchronization. Moreover, the synchronization parameters influence not only the oscillator states   but also the structure of the thermodynamic phases. We therefore also characterize the thermodynamic phase behavior of the Brownian oscillators.

We first confirm the expected existence of parameter regimes with global and local in-phase synchronization. 
More notably, we also find global  anti-synchronization with antiferromagnetic order.  This is surprising because anti-phase synchronization in Kuramoto networks is  generally unstable for system sizes $N>2$ unless the network connectivity is specifically  designed, for example, as a square lattice with nearest-neighbor coupling.  In our system of $N=256$ Brownian oscillators,  such a network is not designed but self-assembles spontaneously  at low temperatures.   Perhaps even more surprisingly, at higher temperatures, anti-synchronization persists in a disorderd, noncrystalline gel-like phase, where it appears to be stabilised by continual  local reorganization of the interaction network, such that the global anti-synchronized order is actively maintained.

This system of Brownian oscillators provides a model representation of colloidal-scale oscillators whose oscillator phases  and particle interactions are coupled. More generally, however, it can also be viewed as a network in which connectivity is updated stochastically according to the relative phases of the oscillators. This perspective may also be relevant to neural systems, where connections between neurons (oscillators) can be dynamic and dependent on their ability to synchronize. Anti-phase synchronization has been reported in some neural systems, but its emergence and stability is challenging to explain within conventional Kuramoto-like models.  Our findings suggest that dynamic  reorganization of these networks may provide a mechanism for sustaining anti-phase synchrony.

\section*{Acknowledgments} 
TEV and MD acknowledge  funding from the European Research Council (ERC) under the European Union's Horizon 2020 research and innovation programme (Grant agreement No.\ ERC-2019-ADG 884902 SoftML).

\section*{Contributions}
Investigation: TEV.
Funding acquisition: MD.
Methodology: TEV, RvR, MD.
Supervision: RvR, MD.
Writing – original draft: TEV.
Writing – review and editing: all authors.

\section*{Competing Interests Statement} 
The authors declare no competing interests.

\bibliography{library}
\begin{figure*}[t!]
    \centering
    \includegraphics[]{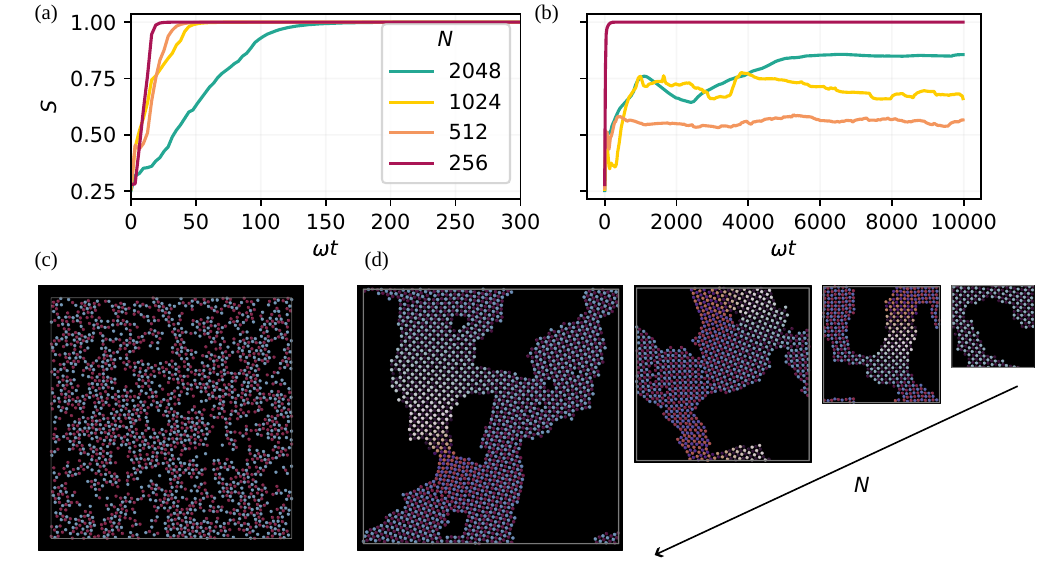}
    \caption{(a) Anti-synchronization order parameter $S$ as a function of time $\omega t$ for  systems with particle numbers ranging from $N=256$ to $N=2048$  and packing fraction  $\eta=0.3$. The reduced temperature is (a) ${k_BT}/\varepsilon=1.2$ and (b) ${k_BT}/\varepsilon=0.6$. The phase-phase coupling strength is $K=-1$,  and the phase-attraction coupling strength is $\delta=-1$. (c) Representative configuration for $N=2048$ at ${k_BT}/\varepsilon=1.2$. (d) Representative configurations for  systems with  particle numbers ranging from $N=256$ to $N=2048$ at ${k_BT}/\varepsilon=0.6$. }
    \label{fig:systemsize}
\end{figure*}
\section{Appendices}

\subsection{System size and phase defects}

As shown in the main text, Brownian oscillators can sustain anti-synchronized states in substantially larger systems than static Kuramoto oscillators. To  investigate this size dependence further, we simulate systems with particle numbers ranging from $N=256$ to $N=2048$. In Fig. \ref{fig:systemsize}(a-b), we plot  the anti-synchronization order parameter $S$ as a function of time for these systems at $\delta=-1$ and $K=-1$, for two different thermodynamic state points. The system in  Fig. \ref{fig:systemsize}(a) corresponds to a packing fraction of $\eta=0.3$ and a reduced temperature of ${k_B T}/\varepsilon=1.2$. At $N=256$, this state point exhibits gel-like, anti-synchronized states. In  Fig. \ref{fig:systemsize}(a), we observe  that all system sizes that we considered $S$ reaches 1, indicating full anti-synchronization, although the time required increases approximately linearly with  $N$. The  snapshot of the $N=2048$ system  in Fig. \ref{fig:systemsize}(c) shows a similarly  disordered, gel-like structure  with full anti-synchronization.

We also perform these simulations at the lower temperature ${k_B T}/\varepsilon=0.6$, where we previously observed crystalline anti-synchronized structures. In Fig. \ref{fig:systemsize}(b), we again plot the anti-synchronization order parameter $S$ as a function of time for the different system sizes. At $N=256$, the system reaches   full anti-synchronization, with $S=1$. For larger system sizes, however, the anti-synchronization remains incomplete, with $S<1$, and the time required to reach the maximum value of $S$ increases substantially.  Representative configurations of these systems in Fig. \ref{fig:systemsize}(d) show phase defects that destroy long-range oscillator phase order. The resulting behavior exhibits quasi-long-range order rather than true global anti-synchronization.

The  presence of long-wavelength fluctuations in our system is perhaps unsurprising in light of spin models. In particular, our Brownian oscillator model is related to the well-studied XY model, which  describes the dynamics of spin vectors on  lattices of different geometries and in different spatial dimensions. In the absence of an external field, the Hamiltonian $\mathcal{H}_{XY}$ of the XY-model is given by 
\begin{equation}
    \mathcal{H}_{XY}(\textbf{s}) = -\sum_{i\neq j}J_{ij}\textbf{s}_i \cdot \textbf{s}_j = -\sum_{i\neq j}J_{ij} \cos (\theta_i-\theta_j),
\end{equation}
where $\textbf{s}_i=(\cos \theta_i,\sin \theta_i)$ is the unit vector representing spin $i$, and $J_{ij}$ is the coupling between spins $i$ and $j$. When the Brownian oscillators crystallize into a largely fixed lattice, their distance-dependent phase-phase couplings can be mapped to a specific  $J_{ij}$ in the XY model, resulting in effectively the same equations of motion. For short-range interactions, such as nearest-neighbor interactions in two dimensions, the XY model has no true long-range order at finite temperatures. In particular, the Mermin–Wagner theorem forbids spontaneous breaking of continuous symmetry, precluding true long-range anti-ferromagnetic order (and hence, global anti-synchronization)  \cite{Mermin1966}.  The model does, however, permit quasi-long-range order. Long-wavelength phase fluctuations, including spin-wave  or Nambu-Goldstone modes, disrupt long-range order. The energy cost of such fluctuations can become arbitrarily small as their wavelength increases \cite{Tong2017}. 

\begin{figure*}
     \centering 
    \includegraphics[]{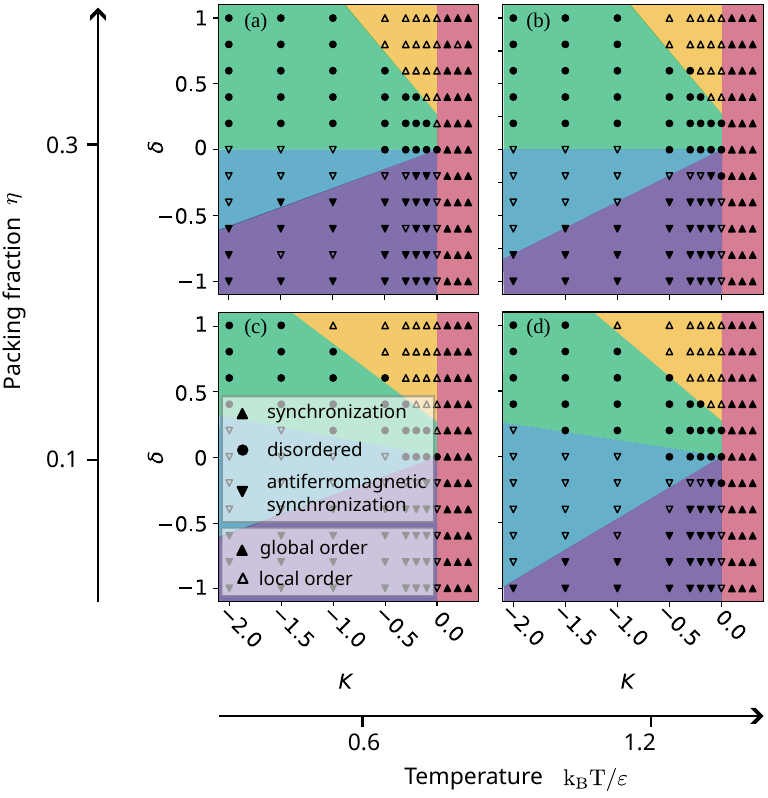}
    \caption{Oscillator state diagram  for a system of $N=256$ Brownian oscillators as a function of phase-phase coupling strength $K$ and phase-attraction coupling strength $\delta$. Five distinct regions are identified using local and global order parameters (see Methods). The state diagrams are calculated (a) at  reduced temperature  $k_BT/\varepsilon = 0.6$ and packing fraction $\eta=0.3$; (b) $k_BT/\varepsilon = 1.2$ and $\eta=0.3$; (c) $k_BT/\varepsilon = 0.6$ and $\eta=0.1$; and (d) $k_BT/\varepsilon = 1.2$ and $\eta=0.1$.}
    \label{fig:SI1}
\end{figure*}

Previous work has shown that two-dimensional self-propelled oscillators with XY-like interactions can exhibit  quasi-long-range order and  even undergo a Berezenskii-Kosterlitz-Thouless (BKT) transition \cite{Rouzaire2025}. This transition is characterized by the loss of quasi-long-range order as defect pairs unbind with increasing  temperature. In our Brownian oscillator system, the representative configurations  in Fig. \ref{fig:systemsize}  also show defects and phase distortions reminiscent of Goldstone modes. These distortions appear most pronounced  near lattice defects and in narrow regions of the self-assembled structure, where defects may be  energetically favored. In most of our simulations, we set the phase diffusion constant to $D_r=0$, analogous to the zero-temperature limit in spin systems. At nonzero $D_r$,  a BKT-like  transition may also occur in our system, but establishing this is beyond the scope of this study.

It is striking that the high-temperature system with ${ k_BT}/\varepsilon=1.2$ in Fig. \ref{fig:systemsize}(a,c) is capable of breaking the continuous O(2) symmetry with such large particle numbers. This apparent long-range order may be related to  the dynamic reorganization of the interaction network as particles move. Such dynamics could make the resulting effective spin-spin interactions longer-ranged, thereby increasing the energetic cost of long-wavelength Goldstone modes.

\subsection{State diagrams}

A state diagram for the thermodynamic state point with reduced temperature ${k_BT}/\varepsilon=0.6$ and packing fraction $\eta=0.1$ was presented in Fig. \ref{fig:phasediagram} of the main text.  We extend the analysis to additional state points, with temperatures up to  ${k_BT}/\varepsilon=1.2$ and packing fractions up to $\eta=0.3$. The resulting four state diagrams are shown in Fig. \ref{fig:SI1}. Across  all temperatures and packing fractions considered, we observe roughly similar oscillator state diagrams. Thus, the oscillator states are remarkably robust, despite substantial differences in  the thermodynamic phases at these state points, as discussed in the main text.

\begin{figure*}
     \centering 
    \includegraphics[]{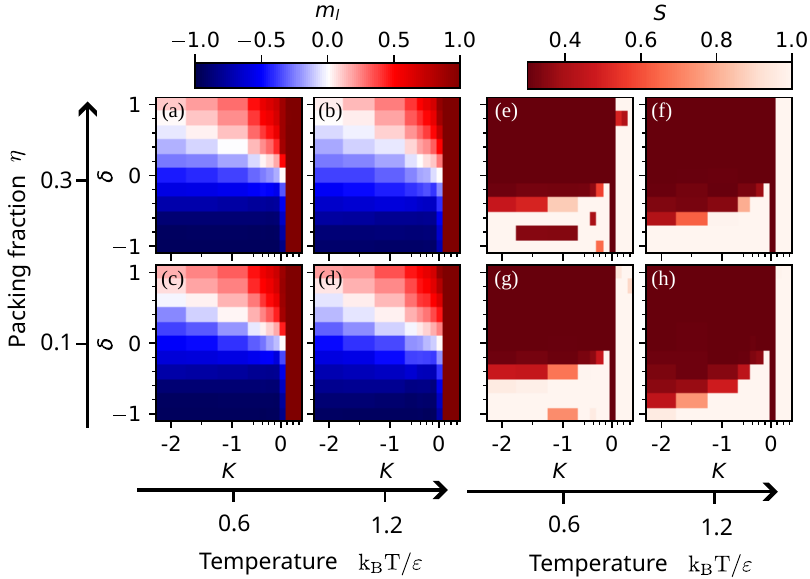}
    \caption{Local order parameter $m_l$ and  global (anti)synchronization order parameter $S$ for a system of $N=256$ Brownian oscillators as a function of phase-phase coupling strength $K$ and phase-attraction coupling strength $\delta$. The order parameters are calculated (a,e) at  reduced temperature  $k_BT/\varepsilon = 0.6$ and packing fraction $\eta=0.3$; (b,f) $k_BT/\varepsilon = 1.2$ and $\eta=0.3$; (c,g) $k_BT/\varepsilon = 0.6$ and $\eta=0.1$; and (d,h) $k_BT/\varepsilon = 1.2$ and $\eta=0.1$.}
    \label{fig:SI2}
\end{figure*}

As described in the Methods section, each point in the state diagrams is classified using  two order parameters; the local order parameter $m_l$ and the global (anti)synchronization order parameter $S$. These quantities are shown in Fig. \ref{fig:SI2}(a) and (b), respectively. We observe several outliers in the global order parameter $S$ within the anti-synchronization regime shown in Fig. \ref{fig:SI2}(b). These deviations are  again  signatures of Goldstone-like modes, which can occur even for systems with $N=256$ particles.

\end{document}